\documentclass[aps,prab,twocolumn,superscriptaddress,nofootinbib,floatfix,longbibliography]{revtex4-2}
\usepackage{graphicx}
\usepackage{booktabs}
\usepackage{amsmath}
\usepackage{amssymb}
\usepackage{xspace}
\usepackage[hidelinks]{hyperref}

\newcommand{\um}{\,$\mu$m\xspace}
\newcommand{\mult}{$\times\!/$\,}

\begin{document}

\title{Conformal Prediction for Generative Surrogates of\\Particle Accelerator Beams at FACET-II}

\author{Jessie Dong}
\email{jessiedong@stanford.edu}
\affiliation{Stanford University, Stanford, California 94305, USA}

\author{Ryan Wu}
\email{rwu4@slac.stanford.edu}
\affiliation{Stanford University, Stanford, California 94305, USA}
\affiliation{SLAC National Accelerator Laboratory, Menlo Park, California 94025, USA}

\author{Auralee Edelen}
\email{edelen@slac.stanford.edu}
\affiliation{SLAC National Accelerator Laboratory, Menlo Park, California 94025, USA}

\author{Mykel J. Kochenderfer}
\email{mykel@stanford.edu}
\affiliation{Stanford University, Stanford, California 94305, USA}

\begin{abstract}
Machine learning surrogates for accelerator beams can be useful for beam optimization, virtual diagnostics, and control in situations where full simulation is too slow. A machine learning surrogate may also produce realistic but inaccurate beams, so operators and controllers need uncertainty bounds with guaranteed coverage. We study two conditional normalizing flow surrogates for the FACET-II high-peak-current, two-bunch beam for plasma wakefield acceleration and find that quantiles of the surrogate samples, reflecting fluctuations in the accelerator simulations, cover the simulations only 8 to 42\% of the time where they should cover 90\%. We apply split conformal prediction, a nonparametric method providing finite-sample coverage guarantees for any model, to estimate calibrated scalar and multivariate prediction bounds for the surrogate samples. For scalar beam parameters and for a ball in the Gaussian base space of the flow that maps to a region covering 95\% of the electrons in 6D phase space, the bounds cover 90\% of new settings from the calibration distribution. Because the flow molds the ball to the beam, its median volume is 5 (drive) and 2 (witness) times smaller than the volume of a Gaussian ellipsoid with equivalent coverage.

We find the bounds identify surrogate failure in strongly compressed bunches, whose slice peak current the surrogate underestimates. When we calibrate bounds separately for each compression regime, the minimum coverage across all regimes increases to 90\% from 61\%. The bounds can be applied to longitudinal phase-space plots as well, and we demonstrate that 100 to 200 calibration points are sufficient to obtain a coverage within 5 percentage points of the nominal coverage. The method provides a way to estimate calibrated prediction bounds for a trained surrogate model without retraining, giving operators and controllers prediction intervals they can rely on.

\end{abstract}

\maketitle

\section{Introduction}

Plasma wakefield acceleration (PWFA) experiments at FACET-II \cite{yakimenko2019} feature a two-bunch beam, consisting of a drive bunch that excites the plasma wake and a witness bunch that is accelerated by the wake \cite{litos2014}. The performance of these experiments depends on the full 6D phase-space distribution of both drive and witness bunches, including their separation, emittance, peak current, and dispersion. The beam needs to be high-peak-current and strongly compressed in the linac, so it typically operates in a regime where the longitudinal phase space is highly sensitive to small changes of the RF phases.

Performing end-to-end full simulation of this beam from photocathode to the experiment is too slow for online beam optimization, virtual diagnostics, and reinforcement learning (RL) control training, which requires thousands of beams. Machine learning surrogates for these applications have been proposed \cite{edelen2018,emma2018}. Generative surrogates, such as conditional normalizing flows \cite{rezende2015,papamakarios2021}, can generate the full 6D beam distribution in under a second. These fast surrogates may also produce realistic but inaccurate beams, especially far from the training data \cite{scheinker2024}, so without uncertainty quantification (UQ), surrogates can be misleading for operators or controllers.

Existing UQ for accelerator surrogates includes ensembles, quantile regression, and Bayesian neural networks \cite{mishra2021,convery2021}. These techniques provide meaningful uncertainty estimates but lack the coverage guarantee necessary to set thresholds, since they do not guarantee that the true value is in the interval with a stated probability on new data. Conformal prediction provides such a guarantee for any model and any error distribution, under the sole assumption of exchangeability between calibration and test data (which is satisfied, for example, when both are independent samples from the same distribution) \cite{vovk2005,lei2018,angelopoulos2023}. Conformal prediction has not yet been widely applied in accelerator physics and, to our knowledge, not for beam dynamics surrogates.

Here, we present a conformal prediction evaluation workflow for generative beam surrogates. As an application, we study two conditional normalizing flow surrogates for the FACET-II two-bunch beam. The workflow takes a trained surrogate and unseen simulations, and returns calibrated prediction bounds for scalar beam parameters, the full 6D phase space, and screen plots, as well as the coverage of the bounds in each compression regime, and the calibration sample size needed. We describe the surrogates and calibration data in Sec.~\ref{sec:surrogate}. We outline the split conformal prediction method and define scoring functions for scalar beam parameters, a 6D phase-space region constructed using the invertible flow, and screen plots and current profiles in Sec.~\ref{sec:conformal}. We apply the workflow to surrogate A in detail in Sec.~\ref{sec:results}, presenting two beam examples at moderate and strong compression, and compare with a second surrogate and its counterpart without a beam latent. We also study how the calibration coverage depends on the number and location of the calibration points, which sets the calibration scan size on the machine. We discuss how the bounds reveal surrogate performance and limitations of the coverage guarantee under machine and controller trajectory distribution shifts in Sec.~\ref{sec:discussion}. Finally, the pipeline for implementing the workflow is described in Appendix~\ref{sec:reportcard}, and the surrogate comparison mapping in Appendix~\ref{sec:commonplane}. A brief version of this work, restricted to surrogate A, can be found in Ref.~\cite{wu2026}.

\section{Surrogate model and calibration dataset}
\label{sec:surrogate}

\subsection{Conditional normalizing flow surrogate model}

The two surrogate models are both conditional normalizing flows \cite{rezende2015,papamakarios2021} that map a spherical Gaussian to the 6D single-bunch distribution of a particle bunch, conditional on the accelerator settings. Both surrogates model the bunches with the same rational-quadratic-spline coupling flow \cite{dinh2017,durkan2019}, identified by a bunch index. A whitening network takes the accelerator settings and the bunch index and provides a mean and a covariance factor, such that the flow model only parameterizes the normalized residual of each particle. Different heads for the survival probability of the witness bunch and the transmission rate of each bunch are conditioned by the accelerator settings. Finally, one latent variable for each beam accounts for the simulated beam-to-beam variation not explained by the accelerator settings, thereby enabling the generation of ensembles of similar beams with fixed accelerator settings.

We define the coordinates of the particles $(x, y, z, p_x, p_y, p_z)$ in a frame in which they all have the same longitudinal position $s$. The longitudinal coordinate $z$ is defined relative to the charge-weighted mean arrival time of the two bunches.

We extract from the surrogate particles the bunch-to-bunch separation, the x and y normalized emittance of each bunch, the peak current (as the slice peak current, the maximum of the 40 slice currents, or the peak of a Gaussian fit to the current profile), and the x and y dispersion of each bunch. For each accelerator setting, we take the median over 8 sampled beams of these parameters, and the spread over the 8 beams is an input to the adaptive intervals of Sec.~\ref{sec:conformal}. Each sampled beam has 4,096 particles per bunch, as in the training simulations.

We analyze 1,000 accelerator settings in about 35 minutes on a CPU for the full median and spread over 8 sampled beams (Appendix~\ref{sec:reportcard}). The median over 8 beams changes by about $0.4\sigma$ between independent samplings, where $\sigma$ is the standard deviation over the sampled beams. This is small compared to the surrogate model error, which is higher than $1.645\sigma$ for most accelerator settings (Sec.~\ref{sec:bars}).

\subsection{Surrogate A}

Surrogate A predicts the beam at the exit of the transverse deflecting cavity XTCAVF with the cavity off, and is conditioned on 37 varied accelerator parameters in the range of operation during the training of the model, namely 12 injector parameters (laser timing, drive pulse delay and duration, total charge and drive fraction, gun phase and field, L0AF phase, solenoid, laser spot size and truncation radius, and cathode mean transverse energy) and 25 linac parameters (RF phases of L0B, L1, and L2, energy offsets of L0B, L1, L2, and L3, BC20 sextupoles and their movers, and final focus quadrupoles and correctors). The RF phases of L1 and L2 set the energy chirp, which determines the bunch compression. Surrogate A has been trained from about 11,000 FACET2-S2E simulations of 4,096 macroparticles per bunch.

\subsection{Surrogate B}

Surrogate B is conditioned on the parameters of the energy-feedback simulation campaigns, which emulate the closed-loop feedback that keeps the beam energy constant at the end of each accelerator section in the real machine. It has the energy offsets at BC14 and BC20, but not at L0B, L1, L2, and L3, as well as the right and left BC20 sextupoles, three quadrupoles (Q19851, Q19871, and Q6E), and two different durations for the two laser pulses, for 35 parameters in total. Surrogate B predicts the beam at the exit of the BC20 chicane MFFF ($s = 979.0$~m). It has been trained with the same setup as Surrogate A.

The beamline between MFFF and XTCAVF ($s = 987.1$~m) only contains the three final focus quadrupoles, four thin correctors, monitors, and drifts. The beam is tracked exactly and in a differentiable way \cite{kaiser2024} through this short section for all different settings of the seven magnets, so we have excluded these parameters from the surrogate model input space. Appendix~\ref{sec:commonplane} uses this model to compare the surrogates at the same location. We also evaluate surrogate B$'$, trained on the same simulation data and trained the same way as surrogate B, but without the beam latent, thereby predicting each beam from the accelerator parameters alone.

\subsection{Calibration and exchangeability}

For each surrogate, we build a calibration set of 1,000 FACET2-S2E simulations with parameters sampled independently from a uniform distribution spanning the range covered in the training set. None of these simulations was used in the training or model selection phase. For surrogate A, the calibration table contains 955 simulations that provide a witness bunch, since in the other 45 the witness bunch is either missing or significantly depleted. This means that the guarantees for the witness bunch apply only to settings where it survives. The calibration table of surrogate B contains 985 simulations, 970 of which provide a witness bunch, and the final focus magnets have the same settings in all 985.

We use a calibration set that spans a much larger range of input parameters for surrogate B than for A (e.g. L2 phase from $-52.0^\circ$ to $-26.0^\circ$ as opposed to $-41.5^\circ$ to $-29.5^\circ$, total charge from 1.40 to 2.30~nC as opposed to 1.59 to 1.61~nC, and sextupole strengths that span 3.7 to 8.3 times wider ranges), so the interval widths of surrogates A and B compare both the range of the input domain and the performance of the two models. Surrogates B and B$'$ have the same calibration set, which allows us to compare them directly.

Conformal prediction \cite{vovk2005} requires the calibration data and the test data to be exchangeable, which holds if they are drawn independently from the same distribution. In practice, this condition can be violated in two important ways. First, the calibration data must not be too similar to the training data, because this would result in underestimated errors on the test data, which in turn results in intervals that are too narrow. We could use the validation set of surrogate A as our calibration set, but we would only obtain coverage of 80 to 91\% for the test settings.

This is because 62\% of the simulations in the validation set have the same injector settings as a simulation in the training set. Second, if the test data come from a different distribution, e.g. in a feedback loop or on the real machine, then the guarantee is not valid, as we discuss in Sec.~\ref{sec:discussion}.

\section{Methods}
\label{sec:conformal}

The overall process of constructing prediction sets consists of (i) training a surrogate model on a training data set, (ii) building a calibration data set that contains simulations with parameter settings that the surrogate was not trained on, (iii) computing, for each parameter setting in the calibration data set, a score that measures how far a simulation deviates from a prediction, and (iv) using conformal prediction \cite{vovk2005,lei2018} on the calibration scores to construct a bound that holds for a given proportion of new parameter settings. Our method can be applied to any surrogate, and the only part that changes for different quantities that are to be bounded is the definition of the scores.

\subsection{Split conformal prediction}

Split conformal prediction \cite{vovk2005,lei2018} turns any predictive model into a method for producing prediction sets with a coverage guarantee. The input to the algorithm is a score function $s(x, y)$, which measures the prediction error of the model for an input $x$ and target $y$ (for example, the absolute error $|y - \hat{y}(x)|$). The algorithm then computes a threshold $q$ from the scores $s_1, \dots, s_n$ of $n$ calibration pairs, and the prediction set $C(x) = \{y : s(x, y) \le q\}$ is returned for a test input $x$, which contains all targets $y$ whose score does not exceed the threshold $q$.

For a miscoverage level $\alpha$, the threshold is the $k$-th smallest calibration score,
\begin{equation}
  q = s_{(k)}, \qquad k = \lceil (n+1)(1-\alpha) \rceil,
  \label{eq:quantile}
\end{equation}
which for $\alpha = 0.1$ is slightly above the 90th percentile of the calibration scores. If the test pair is exchangeable with the calibration pairs, then
\begin{equation}
  P\left[\, y_\mathrm{new} \in C(x_\mathrm{new}) \,\right] \ge 1 - \alpha ,
  \label{eq:guarantee}
\end{equation}

In the case of continuous scores without ties, the coverage is also less than $1 - \alpha + 1/(n+1)$. Eq.~\eqref{eq:guarantee} holds for any predictive model and any distribution of the errors, but it represents an average over the calibration set and over the test data. If the model is worse in some part of the input space than in other parts, then the coverage might be much lower than $1 - \alpha$ in some regions, as long as it is higher in other regions. This is why we always also consider the coverage on parts of the test data.

The main decision in the design of the method is the choice of the score, which defines the shape of the prediction sets.

\subsection{Coverage of one calibration}

The coverage guarantee in Eq.~\eqref{eq:guarantee} is an expectation over the draw of the calibration set. The coverage of a test data set given a fixed calibration set of $n$ pairs is a random variable that has the distribution
\begin{equation}
  \mathrm{coverage} \sim \mathrm{Beta}(k,\, n + 1 - k)
  \label{eq:beta}
\end{equation}
for continuous scores, independent of the predictive model and the score \cite{vovk2012,angelopoulos2023}, where $k$ is defined in Eq.~\eqref{eq:quantile}. The width of this distribution is related to the number of calibration settings needed to achieve a certain accuracy, as discussed in Sec.~\ref{sec:scan} where we design a calibration scan.

\subsection{Group-conditional calibration}

If the inputs fall into groups that are known at prediction time, we can give a group-conditional guarantee by computing a separate threshold for each group,
\begin{equation}
  P\left[\, y_\mathrm{new} \in C(x_\mathrm{new}) \mid g(x_\mathrm{new}) = j \,\right] \ge 1 - \alpha \quad \text{for every } j,
  \label{eq:mondrian}
\end{equation}
which is known as Mondrian conformal prediction \cite{vovk2005}. The downside is that for each group there are fewer calibration points, which means the estimated threshold is noisier, and the prediction interval is wider where the model performs worse.

\subsection{Adaptive intervals}

For the score function that returns the absolute error, the interval has a constant width over the whole input space. For the adaptive interval, the conformalized quantile regression (CQR) algorithm \cite{romano2019} uses two models trained on the out-of-calibration data to predict the 5th and 95th percentiles $\hat{l}(x)$ and $\hat{u}(x)$ of the prediction error $e = y - \hat{y}(x)$. The score function is then $s = \max\{\hat{l}(x) - e,\; e - \hat{u}(x)\}$, and the resulting interval is
\begin{equation}
  C(x) = \left[\, \hat{y}(x) + \hat{l}(x) - q,\; \hat{y}(x) + \hat{u}(x) + q \,\right].
  \label{eq:cqr}
\end{equation}
where $q$ is the threshold of Eq.~\eqref{eq:quantile} computed over the CQR scores of the calibration data. This threshold shifts both boundaries of the interval by the same amount, so the calibration widens or narrows the predicted quantiles by the same amount. Eq.~\eqref{eq:guarantee} holds for the CQR algorithm even when $\hat{l}$ and $\hat{u}$ are poor models, as long as they are trained on a data set that is disjoint from the calibration one.

\subsection{Beam parameter score functions}
\label{sec:mbars}

For single beam parameters, the score function is defined as the absolute error $|y - \hat{y}|$, returning the interval $\hat{y} \pm q$ for each setting. For the beam parameters that vary over orders of magnitude, i.e. emittance and peak current, the $\log y$ error is used instead, returning an interval scaled by a factor $c$, i.e. $\hat{y}/c \le y \le \hat{y}c$. We calibrate on half the data and test on the other half, and repeat this for 500 random splits.

For the adaptive intervals of Eq.~\eqref{eq:cqr}, we train two small gradient-boosted tree models to predict the 5th and 95th percentiles of the errors given the 37 inputs, the prediction, and the standard deviation of the 8 sampled beams. The models are trained on 50\% of the data, and the intervals are calibrated and tested on 25\% each, repeating this process over 40 random splits. For both kinds of intervals we consider the constant prediction interval given by a model that predicts the median for all samples as the first baseline. For the second baseline we use the flow's own uncertainty estimate, which is the median of the 8 sampled beams $\pm 1.645$ times the standard deviation of these beams, where 1.645 is the 95th percentile of the standard normal distribution, so that this range contains 90\% of a normal distribution. This interval would cover 90\% of the settings if the simulation itself were equivalent to an extra sampled beam.

\subsection{Inverse flow-derived 6D region}
\label{sec:mregion}

\begin{figure*}[!tb]
  \centering
  \includegraphics[width=0.95\textwidth]{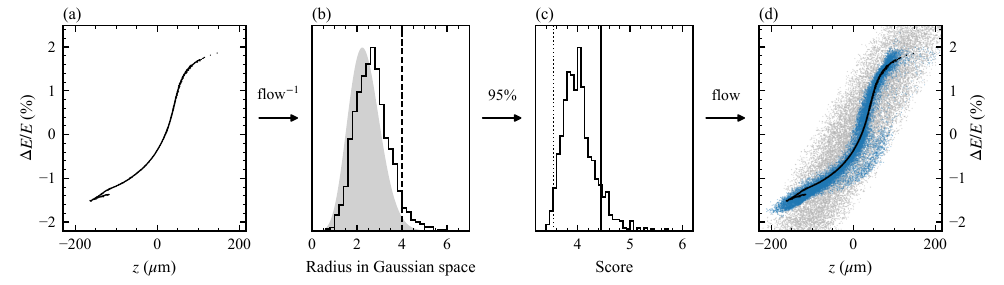}
  \caption{Building of the 6D region for one drive bunch of surrogate A. (a) The particle distribution in the longitudinal phase space, obtained with a simulation. (b) The distribution of their radius in the Gaussian base space when they are pushed back through the inverse flow. The gray represents the distribution obtained with a perfect surrogate, and the dashed line is the 95\% quantile, i.e. the score, Eq.~\eqref{eq:radius}. (c) The score of each calibration setting, compared with the threshold $r$ (solid line), and with 3.55, which would be the score obtained with a perfect surrogate (dotted). (d) The ball of radius $r$ mapped through the flow (blue), compared to the particle distribution (black) and to a Gaussian ellipsoid (gray) with the same guarantee.}
  \label{fig:region}
\end{figure*}

Since the plasma stage depends on the whole beam and not just on one parameter, and since the flow is invertible, a natural 6D region emerges from it (Fig.~\ref{fig:region}). For each setting $x_i$, we push back the simulated particles $\{\mathbf{p}_{ij}\}$ through the inverse flow to the Gaussian base space (with the beam latent, if the surrogate has one, at its prior mean) and define its score as the radius of the ball that encompasses 95\% of the particles,
\begin{equation}
  s_i = Q_{0.95}\left( \left\{ \left\| f^{-1}_{x_i}(\mathbf{p}_{ij}) \right\| \right\}_j \right),
  \label{eq:radius}
\end{equation}
where $f_x$ denotes the flow for setting $x$, and $Q_{0.95}$ stands for the 95\% quantile over the particles of the bunch. If the surrogate is perfect, the pushed-back particles would be distributed as a standard 6D Gaussian in the base space, and the score would be 3.55, i.e. the 95\% quantile of the $\chi$ distribution with six degrees of freedom. The threshold $r$ is simply the quantile of Eq.~\eqref{eq:quantile} over these scores, and the region associated with a new setting $x$ is the image of the ball of radius $r$ through the flow,
\begin{equation}
  R(x) = \left\{ f_x(\mathbf{u}) : \|\mathbf{u}\| \le r \right\}.
  \label{eq:region}
\end{equation}
If the score of a setting is less than or equal to $r$, at least 95\% of the particles are in the ball, which implies that they are in the region, and Eq.~\eqref{eq:guarantee} ensures that at least 95\% of the simulated electrons are in $R(x)$ for at least 90\% of new settings. In Refs.~\cite{fang2025,dheur2025}, a ball in the base space of a flow has been used to guarantee a single vector-valued output. Here we output a whole bunch, so we define a property of the bunch, i.e. the score, to get a guarantee on the fraction of electrons it encompasses.

Its size is derived by the change of variables,
\begin{equation}
  V(x) = \int_{\|\mathbf{u}\| \le r} \left| \det \frac{\partial f_x}{\partial \mathbf{u}} \right| d\mathbf{u},
  \label{eq:volume}
\end{equation}
and estimated by Monte Carlo using 8,192 points uniformly sampled from the ball, in units of the particles. We build a Gaussian ellipsoid, which we compare to our method, constructed in the same way from the mean and covariance of the predicted beam, and with a score and threshold providing the same guarantee.

\subsection{Scores on screen images}
\label{sec:mscreens}

Operators usually assess the beam quality from a screen image, e.g. the longitudinal phase space on the XTCAV screen. The same method applies to this case. We build an image of the longitudinal phase space, whose grid is determined only by the sampled beams, by binning the simulated particles and the mean of 7 sampled beams for each setting. The score is defined as the charge fraction in the wrong zone of the screen, i.e. half of the summed absolute difference between the two normalized images, guaranteeing a bound on the fraction of charge misplaced on the screen. For the current profile, we take the maximum absolute difference between the simulated and predicted profiles, normalized by the peak of the latter, in 64 bins. As a reference, we use another sampled beam instead of the simulation to get the score for a perfect surrogate.

\section{Results}
\label{sec:results}

In each subsection, we report first on surrogate A, then on surrogates B and B$'$. All results are at XTCAVF, where surrogates B and B$'$ are mapped according to Appendix~\ref{sec:commonplane}. The examples presented hereafter are two drive bunches of surrogate A (Fig.~\ref{fig:examples}), with beam 1 at L2 phase $-37.8^\circ$ in the second fifth of the phase range, whose rms length is 57\um, which is also the bunch shown in Fig.~\ref{fig:region}, and beam 2 at $-30.9^\circ$ in the highest fifth, which has been compressed to 18\um.

\subsection{Beam parameter accuracy}
\label{sec:bars}

\begin{figure*}[!tb]
  \centering
  \includegraphics[width=0.95\textwidth]{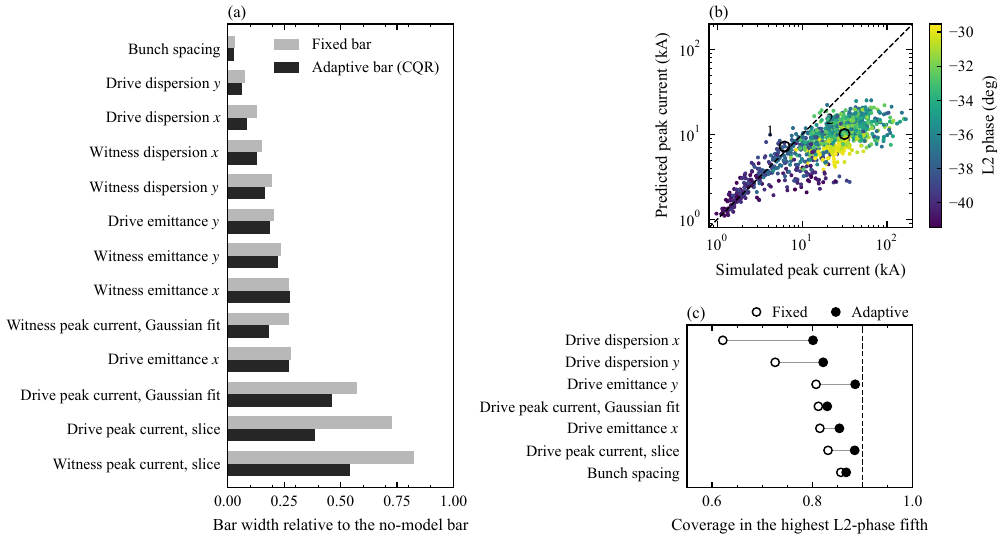}
  \caption{Conformal prediction intervals for surrogate A over 1,000 independent settings. (a) Ratio of interval widths between surrogate and median-predicting model, for fixed (gray) and adaptive (black) intervals. The width is computed using the error in $\log y$ for emittance and peak current. (b) Predicted and simulated peak current for the drive slice for different L2 phases (indicated by color). The dashed line shows the ideal prediction. Beams 1 and 2 are outlined. (c) Coverage for fixed (open circles) and adaptive (filled circles) intervals for the fifth with the highest L2 phase. The 90\% coverage is shown as a dashed line.}
  \label{fig:bars}
\end{figure*}

\begin{table*}[!tb]
  \caption{Conformal prediction intervals at 90\% coverage for XTCAVF, for fixed and adaptive intervals for surrogate A, and for fixed intervals for surrogate B. Adaptive intervals are presented as the median across settings. The intervals for surrogate B are taken from the evaluation pipeline. Due to a different random split the surrogate A intervals in the pipeline rerun are slightly different (Fig.~\ref{fig:surrogates}). The pairs are for x and y planes, or slice peak and Gaussian fit peak current.}
  \label{tab:bars}
  \begin{ruledtabular}
  \begin{tabular}{lccc}
    & \multicolumn{2}{c}{Surrogate A} & Surrogate B \\
    Parameter & Fixed & Adaptive & Fixed \\
    \hline
    Bunch spacing & $\pm$ 7.0\um & $\pm$ 6.6\um & $\pm$ 13.2\um \\
    Drive emittance x, y & \mult1.37, 1.44 & \mult1.36, 1.40 & \mult1.55, 1.71 \\
    Witness emittance x, y & \mult1.42, 1.39 & \mult1.43, 1.36 & \mult1.60, 1.75 \\
    Drive peak current & \mult4.95, 2.55 & \mult2.34, 2.13 & \mult3.74, 1.93 \\
    Witness peak current & \mult2.88, 1.53 & \mult2.00, 1.33 & \mult3.00, 1.97 \\
    Drive dispersion x, y & $\pm$ 37.0, 4.5~mm & $\pm$ 24.0, 3.7~mm & $\pm$ 56.7, 13.4~mm \\
    Witness dispersion x, y & $\pm$ 45.9, 10.1~mm & $\pm$ 39.0, 8.4~mm & $\pm$ 105.1, 23.8~mm \\
  \end{tabular}
  \end{ruledtabular}
\end{table*}

All intervals in Table~\ref{tab:bars} have 89.5 to 90.9\% coverage for the test settings. Relative to the median model interval, the surrogate provides the largest reduction (3\% of the original interval) for the bunch spacing, and the smallest for peak current, which it underestimates [Fig.~\ref{fig:bars}(a)]. The adaptive intervals improve on the fixed ones for the dependent-error case, reducing the interval for the drive slice peak current from \mult4.95 to \mult2.34. The intervals for bunch spacing and emittance are nearly unaffected. For beam 1 the surrogate predicts a peak current of 7.0~kA, while the simulation shows 6.2~kA. For beam 2 the peak current is predicted to be 10.3~kA compared to 31.5~kA [Fig.~\ref{fig:bars}(b)].

Since the beam latent model only models the variability between the simulated beams for a single setting, the sample of the beams does not capture the surrogate error itself. For beam 2 the 8 beams sampled have peak currents of 9.6 to 10.8~kA, which is far off from the simulated 31.5~kA. Over all settings, the flow-based intervals cover the simulation in only 12 to 42\% (surrogate A) and 8 to 34\% (surrogate B) of the settings, depending on the parameter, and cannot be used as a substitute for calibrated intervals.

\begin{figure*}[!tb]
  \centering
  \includegraphics[width=\textwidth]{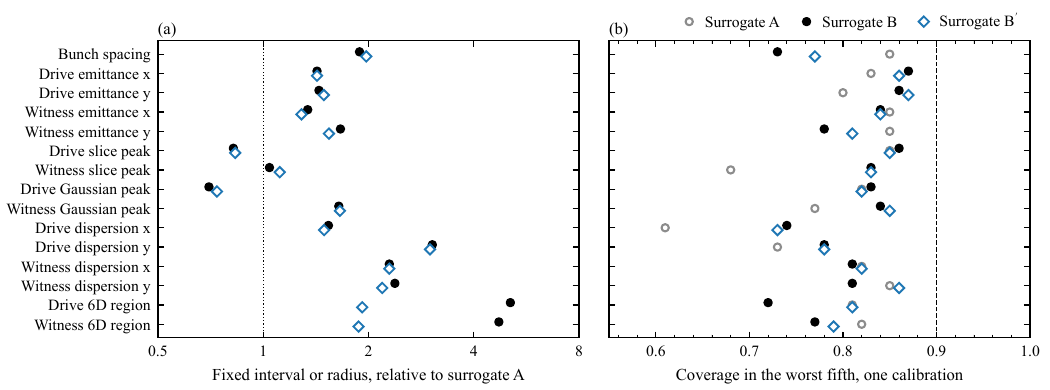}
  \caption{Evaluation of surrogates A, B, and B$'$ for the XTCAVF outputs on their calibration sets. (a) Fixed interval or radius of surrogates B (filled circles) and B$'$ (open diamonds) relative to that of surrogate A, as the ratio of the half-widths for additive intervals, of $\log c$ for multiplicative intervals \mult$c$, and of the radius in excess of the perfect surrogate value 3.58 for the 6D regions. The dotted line indicates equal width. (b) Coverage for the worst fifth in the compression phase using a single calibration, for surrogates A (open circles), B (filled circles) and B$'$ (open diamonds). The 90\% coverage is shown as a dashed line.}
  \label{fig:surrogates}
\end{figure*}

All intervals and regions for surrogates B and B$'$ have 89.9 to 90.3\% coverage on the common calibration set, confirming that all three surrogates satisfy the guarantee (Fig.~\ref{fig:surrogates}). For most parameters the intervals for surrogate B are larger than those for surrogate A ($\pm$\,13.2\um vs. $\pm$\,7.0\um for bunch spacing, while only the drive peak current intervals are smaller, \mult3.74 vs. \mult4.98 for the slice peak). These ratios reflect the differences in both the models and the domain size, as surrogate B has a larger domain (Sec.~\ref{sec:surrogate}). The scalar intervals for surrogate B$'$ are within 8\% of surrogate B.

\subsection{Strongly compressed bunch failures}
\label{sec:groups}

This guarantee holds for the average over the settings, and the surrogate fails to cover the most compressed bunches. In the fifth with the highest L2 phase, the actual coverage rates for the prediction intervals are only 62\% for drive dispersion x and 73\% for drive dispersion y [Fig.~\ref{fig:bars}(c)]. This fifth contains beam 2, which has an actual x drive dispersion 49~mm from the predicted value, beyond the prediction interval of $\pm$\,37.0~mm. The prediction intervals from the adaptive approach improve the coverage in this fifth to 80\% (x) and 82\% (y), reducing but not eliminating the discrepancy.

\begin{figure*}[!tb]
  \centering
  \includegraphics[width=\textwidth]{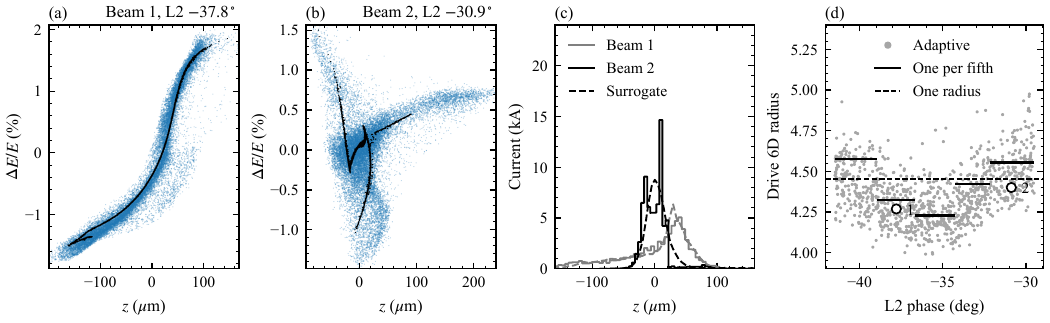}
  \caption{Two examples of drive bunches for surrogate A. (a) Beam 1 (L2 phase $-37.8^\circ$) and (b) beam 2 ($-30.9^\circ$) in longitudinal phase space, with the simulated particles in black and the 6D region with adaptive radius in blue. The radii are 4.27 (beam 1) and 4.40 (beam 2). (c) Current profiles from the simulation (solid) and average of 8 sampled beams (dashed), both with the simulated charge. (d) The radius of the adaptive drive 6D region for each setting plotted against L2 phase (gray points), and the radius for each fifth (solid line), a single radius (dashed line), and for the two example beams (circles).}
  \label{fig:examples}
\end{figure*}

The discrepancies in the drive and witness bunches largely originate in the L2 and L1 phases, as these control the compression for the drive and witness, respectively, as the examples of beam 1 and beam 2 illustrate. Beam 1 has an rms length of 57\um and the surrogate correctly predicts the peak current in the bunch slice to within 13\%. In contrast, beam 2 is compressed to 18\um (predicted 26\um) and contains a sharp spike in its simulated current profile that raises the slice peak current to 31.5~kA, 3.8 times the peak current in a Gaussian fit to the bunch. The surrogate predicts a smooth profile with slice peak current of 10.3~kA, only 1.2 times the peak in a Gaussian fit, while the two Gaussian fit peaks are within 4\% [Fig.~\ref{fig:examples}(c)]. The surrogate correctly predicts the general trend of the current profile in the compressed bunch, but misses the spikes. Over all settings with L2 phase $> -36.7^\circ$, the median predicted peak current in a slice is just 0.36 of the actual value.

To satisfy the guarantee in each compression level range, we use Eq.~\eqref{eq:mondrian} with five levels, the fifths of the L2 phase for the drive and bunch spacing, and the fifths of the L1 phase for the witness. The settings include the phase, so the fifth for a new setting is always known. In each partition, each fifth contains approximately 100 calibration settings.

\begin{figure*}[!tb]
  \centering
  \includegraphics[width=\textwidth]{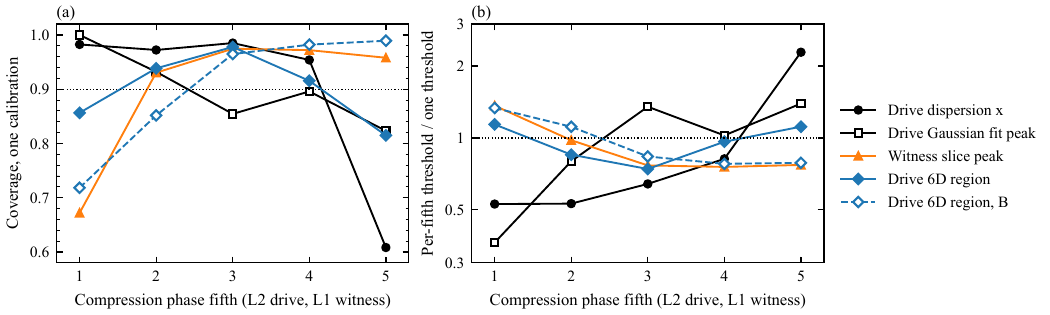}
  \caption{Coverage and thresholds for the groups of compression phase (sorted by increasing compression phase, the L2 phase for the drive scores and the L1 phase for the witness slice peak current). (a) The coverage rate for a single calibration over all settings, with the target coverage rate of 90\% as a dotted line. The coverage for each fifth using a separate calibration for each fifth is 90\% to 91\%. (b) The thresholds for each fifth normalized by the threshold for the single calibration (ratio of the half-widths for the dispersion, $\log c$ for the peak currents, and radius above the perfect-surrogate value of 3.58 for the 6D regions). All the scores are for surrogate A except for the dashed line for the drive 6D region of surrogate B.}
  \label{fig:fifths}
\end{figure*}

Using a single calibration over all settings results in a coverage rate in a single fifth ranging from 61\% to 100\%, while using separate calibrations for each fifth results in the coverage rate in each fifth being 90\% to 91\% [Fig.~\ref{fig:fifths}(a)]. The net result is to widen the threshold where the surrogate is not good and narrow the threshold where the surrogate is good [Fig.~\ref{fig:fifths}(b)]. For example, for the x drive dispersion the threshold increases from $\pm$\,37.0 to $\pm$\,84.6~mm in the fifth with the highest L2 phase (successfully covering the 49~mm error of beam 2) and decreases to $\pm$\,19.6~mm in the second fifth (still covering the 5~mm error of beam 1). The result of calibrating each fifth separately is to turn a guarantee averaged over the settings into a guarantee for each mode of operation, at the cost of approximately five times as much calibration data to obtain a comparable precision in each group.

The worst-fifth coverage for the witness slice peak current and the drive dispersion x is better for surrogates B and B$'$ than for surrogate A [Fig.~\ref{fig:surrogates}(b)], although their fifths span a wider range of phases.

\subsection{6D region size and shape}
\label{sec:region}

For surrogate A the thresholds are $r = 4.45$ (drive) and $r = 4.67$ (witness), yielding on test 95\% coverage for 89.5\% (drive) and 89.9\% (witness) of the beams. The median 6D region volume is 0.19 (drive) and 0.49 (witness) times the volume of the Gaussian ellipsoid. This is because the threshold is defined in the base space, where the surrogate and Gaussian scores are similar, and the transformation of the 6D region is tied to the transformation of the predicted beam. The 6D region tracks the curved longitudinal phase space of beam 1, as opposed to the ellipsoid, which must be convex and so occupies void space in the vicinity of the beam [Fig.~\ref{fig:region}(d)]. As with the scalar intervals, the coverage of the drive 6D region is only 81\% in the L2 phase worst fifth [Fig.~\ref{fig:fifths}(a)].

Without calibration, the 6D flow region is not a valid bound. The radius-3.58 region that contains 95\% of the electrons for the ideal surrogate yields 95\% simulated electron coverage in only 3\% of surrogate A settings and in no surrogate B settings. The Gaussian ellipsoid of that radius does not provide 95\% coverage for any setting of either surrogate.

The two interval methods can be extended to the 6D region. If the threshold is set separately for each compression-phase fifth, then every fifth is 90 to 91\% covered, with the largest drive radius in the two outer fifths (4.58 and 4.55) and the smallest radius in the middle fifth (4.23) [Fig.~\ref{fig:examples}(d)]. This yields a median 6D region volume of 0.92 (drive) and 0.95 (witness) times the volume of the unsplit 6D region.

Alternatively, the threshold can be set as a function of the settings by a gradient-boosted tree model that maps the 37 inputs and the predicted beam parameters to a log score for the settings, analogous to the adaptive intervals. After conformal scaling of the log score, the score is the ratio of the observed and predicted radius. The score model for each setting is trained without that setting.

The adaptive threshold has a range of 4.10 to 4.66 (5th to 95th percentile) for the drive bunch and it increases at both ends of the L2 phase range, as does the threshold per fifth [Fig.~\ref{fig:examples}(d)]. The 6D region with adaptive thresholds maintains 90\% (89.6\% drive, 91.0\% witness) coverage and it has a median volume of 0.78 (drive) and 0.80 (witness) times the volume of the unsplit 6D region, or 0.15 and 0.36 times the volume of the Gaussian ellipsoid. The adaptive thresholds are 4.27 for beam 1 and 4.40 for beam 2, and the 6D regions track the bunches with the 6D region for beam 1 being a thin band in the S-shaped longitudinal phase space of beam 1 and the 6D region for beam 2 being a thick central core with extensions in the beam 2 folding [Figs.~\ref{fig:examples}(a) and \ref{fig:examples}(b)]. The adaptive threshold improves the coverage in the worst-fifth of the drive beam from 81\% to 88\% but does not improve the coverage in the fifth with the lowest phase, which remains 85\%. Coverage in every range still requires separate calibrations per fifth.

\begin{table}[!tb]
  \caption{6D region and screen scores for surrogates A, B, and B$'$ at XTCAVF from the evaluation pipeline, for the drive and witness bunches. The volume of the region is relative to the Gaussian ellipsoid. The slice spread ratio is the ratio of the simulated to predicted slice energy spread. Radius 3.58 is the threshold for the perfect-surrogate region for 4,096 particles. The results for surrogate A are generated by running the pipeline a second time, with a random resplitting of the data, leading to slightly different results than those presented in Secs.~\ref{sec:region} and \ref{sec:screens}.}
  \label{tab:surrogates}
  \begin{ruledtabular}
  \begin{tabular}{lccc}
    Score & A & B & B$'$ \\
    \hline
    6D radius $r$ & 4.45, 4.69 & 8.01, 8.82 & 5.25, 5.66 \\
    Region / ellipsoid & 0.19, 0.49 & 3.25, 31.7 & 0.23, 0.59 \\
    Image bound, $32 \times 32$ & 0.60, 0.70 & 0.60, 0.75 & 0.58, 0.74 \\
    Slice spread ratio & 0.67, 0.49 & 0.80, 0.74 & 0.80, 0.71 \\
    Usable witness & 955 of 1,000 & 970 of 985 & 970 of 985 \\
  \end{tabular}
  \end{ruledtabular}
\end{table}

For the difference between the surrogates we find the largest value in the 6D region (Table~\ref{tab:surrogates}). Surrogate B has a threshold radius 8.01 (drive) and 8.82 (witness), and it encloses volumes which are 3.3 (drive) and 32 (witness) times as large as the Gaussian ellipsoid. On the contrary, the volumes of surrogate A are 5 and 2 times smaller than the ellipsoid. The 6D region is particularly poor for the drive bunch of surrogate B at the lowest L2 phase, where one calibration covers it in only 72\% of the settings [Fig.~\ref{fig:fifths}(a)], while one radius per fifth, from 7.03 to 9.50, decreases the median volume to 0.19 (drive) and 0.58 (witness) times that of the single-radius region.

\begin{figure*}[!tb]
  \centering
  \includegraphics[width=0.95\textwidth]{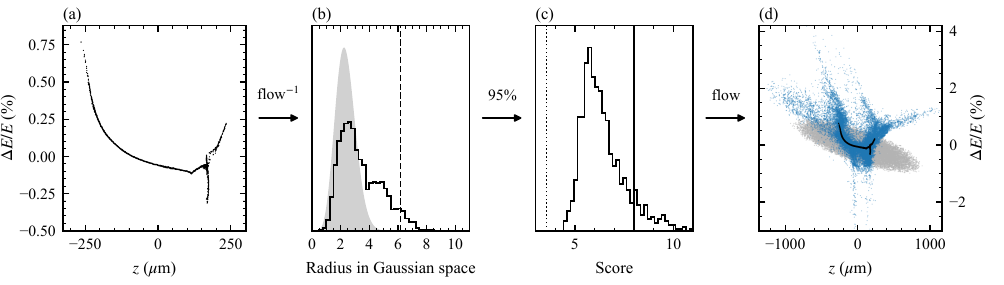}
  \caption{The 6D region of a drive bunch of surrogate B, as in Fig.~\ref{fig:region}. (a) Longitudinal phase space of simulated particles, with a larger zoom than in (d). (b) Gaussian base space radius of these particles, with the distribution of a perfect surrogate shown in gray and the 95\% radius (score) as a dashed line. (c) Scores of all the settings in the calibration set, with the threshold $r$ (solid line) and the value 3.55 for a perfect surrogate (dotted). (d) Ball of radius $r$ transformed by the flow (blue), simulated particles (black) and Gaussian ellipsoid corresponding to the same guarantee (gray).}
  \label{fig:regionb}
\end{figure*}

The broadness of the 6D region for surrogate B is not related to a translation of the whole beam nor to a sharper predicted energy spread. When we consider simulated beams shifted in such a way that their 6D center of mass coincides with that of the predicted beam, the threshold radius decreases only slightly, from 8.01 to 7.84 (drive) and from 8.79 to 7.82 (witness), considering all the settings in the calibration set, while it goes from 4.45 to 4.39 and from 4.68 to 4.44 for surrogate A. The median drive score is 6.20 for settings predicting a smaller energy spread than the simulated one and 6.12 for the other settings.

In the bunch example of Fig.~\ref{fig:regionb}, only 17\% of the particles between the 10th and 90th percentile of $z$ are situated outside a base space radius of 4 while 80\% and 93\% of the particles in the two outer tenths are outside [Fig.~\ref{fig:regionb}(b)], so the flow is correctly predicting the middle of the bunch but does not correctly predict the two extreme parts. When the threshold radius is determined by this kind of mistake, the resulting region becomes broad. If we consider a standard 6D Gaussian, only a proportion $6 \times 10^{-12}$ of the samples are outside a radius of 8.01, while $3 \times 10^{-3}$ of them are outside a radius of 4.45 of surrogate A, so the region of surrogate B is reaching out into the tails of the base distribution, which are almost empty of training particles, and the flow maps that portion of the ball into particles very far from the beam [Fig.~\ref{fig:regionb}(d)].

Most of this difference is due to the beam latent. Surrogate B contains part of the information about the inputs in its beam latent, which is set by the 6D score to its prior mean (Sec.~\ref{sec:mregion}), so this information is lost when mapping to the base space. Surrogate B$'$, trained on the same simulations but without a beam latent, has a threshold radius 5.25 (drive) and 5.66 (witness) and a volume which is 0.23 (drive) and 0.59 (witness) times the volume of the Gaussian ellipsoid, while maintaining the same scalar intervals to within 8\% of those of surrogate B (Fig.~\ref{fig:surrogates}). This problem is only visible through the 6D score, because the intervals, the bounds of the image, and the slice energy spread are almost equal for surrogates B and B$'$ (Table~\ref{tab:surrogates}).

\subsection{Longitudinal phase space energy smearing}
\label{sec:screens}

\begin{figure*}[!tb]
  \centering
  \includegraphics[width=\textwidth]{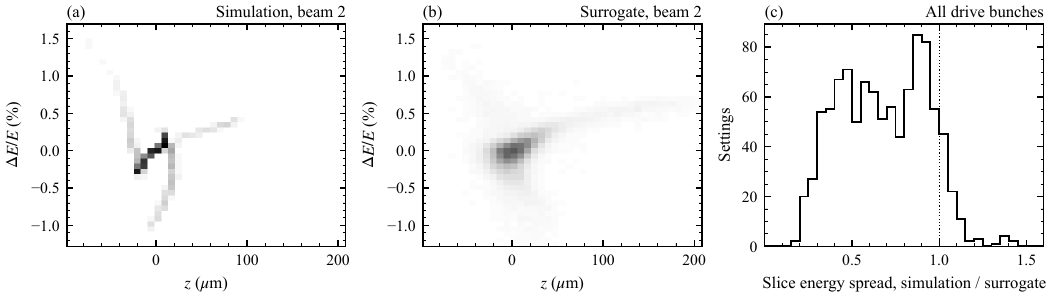}
  \caption{Longitudinal phase space of beam 2 for surrogate A, (a) simulation result and (b) surrogate prediction as average of 7 sampled beams. (c) Ratio of simulated to predicted median slice energy spread over 20 slices for all drive bunches. The dotted line marks a ratio of 1. Plots (a) and (b) have the same discretization and color scale.}
  \label{fig:screens}
\end{figure*}

\begin{table}[!tb]
  \caption{Bounds of surrogate A at 90\% coverage for longitudinal phase space images expressed in (a) proportion of misplaced charge and (b) maximal difference of current profile divided by the predicted peak (value for ideal surrogate in parentheses).}
  \label{tab:screen}
  \begin{ruledtabular}
  \begin{tabular}{lcc}
    Score & Drive & Witness \\
    \hline
    Image, $16 \times 16$ & 0.45 (0.05) & 0.55 (0.05) \\
    Image, $32 \times 32$ & 0.60 (0.08) & 0.70 (0.09) \\
    Image, $64 \times 64$ & 0.74 (0.15) & 0.79 (0.16) \\
    Current profile & 1.44 (0.14) & 1.44 (0.18) \\
  \end{tabular}
  \end{ruledtabular}
\end{table}

The 90\% bound on the misplaced charge is very broad (Table~\ref{tab:screen}). On a $32 \times 32$ grid, 45\% of the charge is misplaced for the median drive bunch and 49\% for beam 2, compared to 7\% for an ideal surrogate. This is not caused by errors in centroid or spread of the bunch, since over the 240 drive bunches the median shift of the centroid is at most 0.06 times the predicted rms size and the median ratio between the simulated and predicted rms size is 1.03 in $z$ and 1.00 in energy. If the images are realigned to their centroids, the performance score is not improved. Rather, the surrogate smears the beam in energy, and the median slice energy spread of the simulation is only 0.66 times the predicted one [Fig.~\ref{fig:screens}(c)]. The consequence of this smoothing is that a thin folded structure in the longitudinal phase space of beam 2 in the simulation [Fig.~\ref{fig:screens}(a)] becomes a thick band in the surrogate prediction [Fig.~\ref{fig:screens}(b)]. The effect is also visible in the current profile, for which the 90\% bound on the maximal difference is 1.44 times the predicted maximum.

The bounds for the image and profile lose coverage at the boundary of the compression region as is the case for the beam parameters. In the fifth with the highest L2 phase the bounds cover the drive image in 72\% and the drive current profile in 76\% of the settings. For surrogate B, the ratio between the simulated and predicted slice energy spread is much closer to 1, with 0.80 (drive) and 0.74 (witness) compared to 0.67 and 0.49 for surrogate A (Table~\ref{tab:surrogates}). The image bounds of surrogate B are similar to those of surrogate A.

\subsection{Calibration scan design}
\label{sec:scan}

\subsubsection{Number of settings}

So far, all calibration sets are generated in simulation. If a surrogate is applied on a real machine, the calibration has to be performed on measurements. This costs beam time, so we are interested in the minimal number of settings for a calibration scan.

We randomly sample $n$ calibration settings from the calibration set of surrogate A, perform the calibration and test the surrogate on the remaining settings. The experiment is repeated 2,000 times for each $n$. The mean coverage is always 90 to 91\% independent of the number of settings $n$ between 10 and 500, as expected by Eq.~\eqref{eq:guarantee}. Only the variability between calibration sets depends on $n$ [Fig.~\ref{fig:scan}(a)].

90\% of the calibration sets have a test coverage from 84 to 95\% and from 86 to 94\% if 100 and 200 calibration settings are used, respectively, which is in line with Eq.~\eqref{eq:beta}. The interval is at most 5\% wider for 50 settings and up to 26\% wider for 10 settings, compared with 500 settings. With fewer than 9 settings, no finite interval reaches 90\% coverage.

A calibration scan with 100 to 200 settings allows one to get the coverage within $\sim$5 percentage points of the target value. Approximately 110 calibration settings are necessary to achieve an error of $\pm 5$ percentage points in 90\% of the calibration sets. This is the number required for the calibration of each fifth if all are calibrated independently.

\subsubsection{Placement of the settings}

The quantile range of the coverage from Eq.~\eqref{eq:beta} assumes randomly drawn settings. It could be that a more systematic distribution, e.g. Latin hypercube \cite{mckay1979}, narrows this range. To check this, we sample calibration sets from a common pool of 1,000 settings. The settings are either sampled randomly or distributed such that there is one calibration setting in each $1/n$-th of the compression phase range. The coverage of the remaining settings is evaluated over 1,000 calibrations.

\begin{figure}[!tb]
  \centering
  \includegraphics[width=\columnwidth]{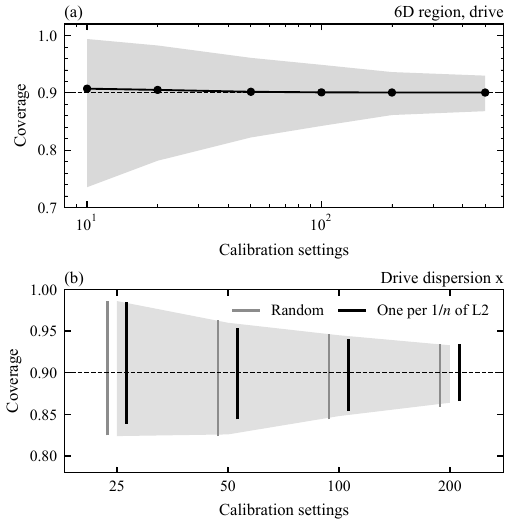}
  \caption{Calibration size and location for surrogate A. (a) The 6D coverage of the drive bunch is shown for one calibration with $n$ random points. The circles and shaded region show the mean and 5th to 95th percentile range of the coverage over 2,000 calibrations of random points. (b) The 5th to 95th percentile range of the x-dispersion coverage over 1,000 calibrations of random points (gray) or points distributed one per $1/n$-th of the L2 phase interval (black) compared to the coverage interval of Eq.~\eqref{eq:beta} (shaded). The dashed lines indicate the nominal coverage of 90\%.}
  \label{fig:scan}
\end{figure}

Random points give a similar interval of coverage to Eq.~\eqref{eq:beta}. Similarly, distributing points one per $1/n$-th of the compression phase interval gives the same quantile intervals of bunch spacing, slice peak currents, and 6D radii (within 1 percentage point). It reduces the quantile interval of the x-dispersion from 82.4--96.3\% to 84.4--95.4\% at $n = 50$ [Fig.~\ref{fig:scan}(b)]. Space-filling designs can only improve the variance for the additive part of the response \cite{stein1987}. Here the response is the indicator variable for the coverage of a point, $\mathbb{1}\{s \le q\}$, and the additive part, which is modelled by a cross-validated additive model, accounts for 1 to 5\% of the variance of most scores, 16\% for the witness slice peak current, and 26\% for the x-dispersion. So a complete Latin hypercube design over all of the variables would only improve the quantile intervals by a factor of $\sqrt{1 - 0.05} \approx 0.98$ for most of the scores and 0.86 for the x-dispersion. The random points are nearly as good as a space-filling design for an experimental calibration scan, where the number of points is more important than their location.

\section{Discussion}
\label{sec:discussion}

\subsection{Sources of surrogate error}

The error bounds indicate three sources of error for the surrogates. (i) Surrogate A averages out the peaks of strongly compressed bunches and underestimates the peak current of beam 2 by a factor of 3 but gives the fitted Gaussian peak current within 4\%. It also blurs the beam energetically, and the median of the slice energy spread is 1.5 times that of the simulation, which is visible in the image bounds but not the projected beam sizes. (ii) Surrogate B encodes part of the dependence on the inputs into the beam latent variables, which is visible only in the 6D score and not in the scalar intervals, image bounds, and slice energy spread. The 6D score is sensitive to the joint distribution of the particles in 6D, and so it sees errors that are invisible in the projected quantities.

(iii) The error increases towards the edges of the domain of training. The 6D score of the drive bunch increases towards both ends of the L2 phase domain [Fig.~\ref{fig:examples}(d)]. In the lowest fifth, for example, the bunch is long and less sensitive to the phase, and the log of the fitted peak current of the simulation changes by only 0.22 per degree of L2 phase compared to 0.65 in the second fifth, but the median drive score is 4.05 in the lowest fifth and 3.91 in the second. Across all 37 inputs, the median score in the outer tenths of the domain exceeds that in the middle 80\% of the domain the most for the L2 phase (by 0.17) and the drive fraction (by 0.15), and by less than 0.08 for the rest. The error is mainly due to the inaccuracy of the surrogate at the edges of its training domain of the inputs that determine the drive bunch, and less due to the sensitivity of the beam to the phase. The coverage is restored by calibrating each range separately, as in Sec.~\ref{sec:groups}, and the error likely would be reduced by training on a slightly larger domain than the operational one.

Different aspects of the pipeline are concerned with different questions, and although the average coverage validates the bound, it is blind to the failure modes. The failures are visible in the coverage in the fifths. The adaptive intervals are sensitive to the input dependence of the error, and contract the bounds for the peak current and dispersion, but are insensitive for the bunch spacing and emittance. The 6D score is sensitive to the joint distribution of the particles. The image score is sensitive to the blurring of the beam energetically. The study of the calibration size is concerned with the duration of a calibration scan. The guarantee holds for any surrogate, so these checks do not decide which surrogate is correct, but they show which surrogate produces the tightest bounds for each quantity, namely surrogate B for the peak current of the drive bunch, surrogates A and B$'$ for the 6D beam, and surrogate A for the transverse parameters in its smaller domain.

\subsection{Distribution shift}

We note that Eq.~\eqref{eq:guarantee} requires exchangeability of the calibration and test data, which holds for test inputs drawn like the calibration data, since both surrogates were calibrated over random samples from the training domain. There are at least two cases where this assumption may not hold. First, while the machine may be expected to output a beam that is similar to the simulated beam, errors in the model of the machine, RF and laser drifts, and the finite resolution of the diagnostics will cause the beam to differ. This will lead to a situation where the guarantees on the surrogate, obtained by calibrating in simulation, may not hold for the beam on the machine.

This will apply to any measured observable, e.g., XTCAV images or scalar beam parameters. If one were to perform a calibration scan on the machine, obtaining calibration data as pairs of input and measured outputs, Sec.~\ref{sec:scan} implies that one could take around 100 to 200 random input samples and achieve an empirical coverage error of within 5 percentage points from the target. Then, comparing the surrogate quantiles from simulation and on the machine would allow one to disentangle the surrogate approximation error from the simulation-machine discrepancy. Note that, as the machine drifts in time, time-sequential data are not exchangeable, but one could monitor exchangeability of the data online \cite{vovk2003} and be warned if the calibration becomes obsolete.

Secondly, if the controller trained on the surrogate is used to select the next input sample to be queried, then the inputs of a trajectory will be correlated. In this case, the coverage can be defined at the single-input level, at the level of simultaneous coverage along a trajectory, or as a long-term average coverage over a trajectory, and requires a distinct calibration procedure. Single-input level coverage can be calibrated over rollouts of the same controller, simultaneous coverage along a trajectory can be calibrated using a single trajectory score, e.g., the maximum normalized error along the trajectory \cite{stankeviciute2021,lindemann2023}, and long-term average coverage can be calibrated online using adaptive methods that change the threshold with the observed errors \cite{gibbs2021}. In case the controller shifts the input distribution in a known manner, the threshold can be adjusted using weighted conformal prediction \cite{tibshirani2019,fannjiang2022}, or if unweighted, one can bound the coverage degradation with the distance between the distributions \cite{barber2023}. Finally, the adaptive intervals can directly inform the controller, in the sense that if it drives the surrogate to large predicted errors, then it is likely outside the trustworthy regime of the surrogate.

\section{Conclusion}

We used split conformal prediction to quantify prediction-specific uncertainties of two normalizing flow surrogates for the FACET-II two-bunch beam. The uncertainty that these surrogates provide on their own covers at most 42\% of the settings from simulation, where it should cover 90\%. Their calibrated intervals, fixed or adaptive, are able to achieve the target coverage of 90\% when evaluated on scalar parameters. For the full 6D phase space, the calibrated 6D regions of the first surrogate, which follow the curved shape of the beam's longitudinal phase space, are 5 (drive) and 2 (witness) times smaller than the respective Gaussian ellipsoids with the same guaranteed coverage. We showed that the surrogate's average coverage is deceptive, as the surrogate does not perform well when the beam is highly compressed. For this regime, the coverage of the surrogate's intervals can be as low as 61\%. If we calibrate the intervals separately for each regime, we recover the target coverage of 90\% for each regime, at the cost of widening the surrogate's intervals for the worst-case performance regimes, i.e., highly compressed and near the training boundaries.

We used conformal prediction to evaluate the surrogate's output for screen images and current profiles. We observed that the first surrogate tends to produce a smeared-out beam in energy. The bounds of the surrogate, calibrated on around 100 to 200 random input samples, are able to achieve an empirical coverage error of within 5 percentage points from the target. We showed that the quantile ranges of coverage are only reduced if the samples are spread out in the compression regime for score functions that depend heavily on it. This determines the number of input samples from the machine and where to evaluate them. We evaluated the surrogate trained at the BC20 chicane exit and showed that it predicts the peak current better but the 6D beam much worse. The difference arises mainly from the latent encoding of the beam, as a latent-less trained version of the surrogate reduces the 6D region by a factor of 14 (drive) and 53 (witness) with respect to the Gaussian ellipsoid, while the surrogate's scalar intervals remain within 8\% and the image bounds barely change.

We showed that our uncertainty quantification method is general-purpose, as it only requires a model and an independent calibration set, making it applicable to any accelerator surrogate. Our 6D uncertainty quantification method is general-purpose as it is applicable to any flow surrogate. Our theoretical guarantee holds on the simulator and for the input samples of the same distribution as the calibration set. Future work includes calibrating the surrogate on the machine and extending the guarantee to the trajectories of a reinforcement learning controller.

\begin{acknowledgments}
We would like to thank the Stanford Intelligent Systems Laboratory (SISL) and the FACET-II team at SLAC National Accelerator Laboratory for their valuable discussions and feedback. This material is based upon work supported in part by the U.S. Department of Energy under Contract No. DE-AC02-76SF00515.
\end{acknowledgments}

\appendix

\section{Evaluation pipeline}
\label{sec:reportcard}

We constructed our analysis in the form of an evaluation pipeline so it can be run repeatedly when new simulations or data are available or a surrogate is retrained. The pipeline accepts a surrogate and a calibration set as inputs and outputs the fixed and adaptive intervals, coverage, normalized interval widths, coverage in each fifth of the compression phase, both with one calibration for all settings and with one calibration per fifth, the 6D radius and its volume relative to a Gaussian ellipsoid, image and current profile limits, the ratio of the slice energy spread, and the number of calibration points required (Eq.~\eqref{eq:beta}). The pipeline only requires a generic surrogate interface to generate beam predictions for a batch of settings, and for an invertible surrogate, the inverse map from particles to the base space and a method to compute volumes, so the pipeline can be used with any surrogate architecture. A full run on a CPU takes about 35 minutes on average to evaluate 1,000 settings. The map to the base space for surrogate B$'$ only depends on the machine settings, as it does not have a beam latent.

\section{Mapping surrogate B to XTCAVF}
\label{sec:commonplane}

While surrogate B was designed to predict the beam at MFFF, surrogate A was trained to predict the beam at XTCAVF, which is located 8.1~m downstream. MFFF is the last location where the beam is affected strongly by nonlinear elements, and after it the beam is subject only to the focusing magnets and drifts of the final focus. We compare the two surrogates at XTCAVF by transporting both the surrogate B simulation and prediction from MFFF to XTCAVF through a differentiable model of the final focus stretch \cite{kaiser2024}. The model is composed of three quadrupoles, four correctors, and drifts and applies drift-kick-drift tracking with the optics fixed to the setting of the calibration campaign. This is the same approach that was taken during the development of the energy-feedback surrogates. Forward-backward tracking through a reversed stretch returns particles to within $4 \times 10^{-13}$ of the rms beam size. The absolute value of the log-determinant of the Jacobian of the forward map is below $6 \times 10^{-7}$ for 512 particles and 8 settings, confirming the volume preservation of the final focus stretch.

The predicted change in bunch spacing from MFFF to XTCAVF by the model agrees to within about 0.1\um with the simulated change in five FACET2-S2E settings, none of which suffer from beam loss. For example, the values are 0.62 and 0.63\um and 2.39 and 2.45\um. The model does not include apertures. We find that 24 of 983 settings lose more than 1\% of the witness charge through the stretch, and 12 of them lose more than 10\%. In the settings that we checked, the witness bunch was off axis by 2.5 to 6~mm as it entered the stretch. In these settings the mapped beams differ from the simulated XTCAVF beams, and the comparison is restricted to the beam without losses.

Since the transport $T$ is deterministic and exactly invertible, the transported surrogate $T \circ f_x$ maps the transported simulation $T(\mathbf{p})$ to the same base point $f_x^{-1}(\mathbf{p})$ as before, so the score (Eq.~\eqref{eq:radius}), threshold, and 6D coverage remain the same at both planes. The only potentially different values are the volume (Eq.~\eqref{eq:volume}) and the Gaussian ellipsoid. Because $T$ preserves volumes, only the latter changes. The radius of the 6D region predicted by surrogate B is the same at MFFF and XTCAVF, while the ratio of its volume to that of the Gaussian ellipsoid changes from 3.72 to 3.25 (drive) and from 33.7 to 31.7 (witness).

The same mapping is applied to surrogate B$'$. The intervals of surrogate B for the bunch spacing and emittance at MFFF and XTCAVF differ by no more than 0.03, because these values are not affected strongly by the final focus stretch. The intervals for the dispersion vary with the stretch optics.

\end{document}